\documentclass[11pt,a4paper]{article}

\usepackage[T1]{fontenc}
\usepackage[utf8]{inputenc}
\usepackage[english]{babel}
\usepackage{csquotes}
\usepackage[a4paper,margin=2.5cm]{geometry}
\usepackage{microtype}

\usepackage{amsmath, amsthm, bm}
\usepackage{cmbright}
\usepackage{dsfont}

\usepackage{graphicx}
\usepackage[table]{xcolor}   %
\usepackage{array, tabularx}
\usepackage{siunitx, booktabs, multirow, longtable}
\usepackage{rotating}
\usepackage{float}
\usepackage[section]{placeins}
\usepackage{caption}
\usepackage{capt-of}
\usepackage{tikz}
\usetikzlibrary{positioning,matrix}
\usepackage{pgfplots, pgfplotstable}
\pgfplotsset{compat=1.18}

\usepackage[numbers,sort&compress]{natbib}

\usepackage{authblk}

\usepackage[colorlinks=true, allcolors=blue!60!black]{hyperref}
\usepackage{orcidlink}

\theoremstyle{definition}
\newtheorem{rmk}{Remark}

\newcommand{\stack}[1]{\begin{tabular}[b]{@{}c@{}}#1\end{tabular}}

\title{\textbf{Calibration-Free LIBS via Maximum Likelihood Parameter Estimation:}\\an Application to Rare-Earth Permanent Magnet Quantification}

\author[1,2]{Santos Michelena\,\orcidlink{0009-0003-5082-5932}\thanks{Corresponding author: \href{mailto:santos.michelena@centralesupelec.fr}{santos.michelena@centralesupelec.fr}}}
\author[1]{José Picheral\,\orcidlink{0000-0001-9571-8151}}
\author[1]{Maxime {Ferreira Da Costa}\,\orcidlink{0000-0003-0073-8825}}
\author[2]{Benoît {Da Costa}}
\author[2]{Luc Augis}

\affil[1]{Laboratoire des Signaux et Systèmes (L2S), CentraleSupélec, Université Paris-Saclay, 3 rue Joliot-Curie, 91190 Gif-sur-Yvette, France}
\affil[2]{IUMTEK, 503 rue de Belvédère, 91400 Orsay, France}

\date{}

\hypersetup{
    pdftitle={Calibration-Free LIBS via Maximum Likelihood Parameter Estimation: an Application to Rare-Earth Permanent Magnet Quantification},
    pdfauthor={S. Michelena, J. Picheral, M. Ferreira Da Costa, B. Da Costa, L. Augis},
}

\begin{document}

\maketitle

\begin{abstract}
    Calibration-free laser-induced breakdown spectroscopy (CF-LIBS) determines the elemental composition of a sample from its spectrum without calibration standards. Simulation-based CF-LIBS fits a radiative-transfer model to the measured spectrum, but requires Stark broadening parameters for every modeled line, and these are missing for many elements, including the lanthanides. We formulate quantification as maximum likelihood estimation under a single-zone LTE plasma model and a heteroscedastic noise model calibrated from repeated shots, and solve it by deterministic, gradient-based constrained optimization. Line widths are tied to the electron density through tabulated Stark parameters where available, and estimated from the data otherwise. From the same formulation, we derive the constrained Cram\'er--Rao bound and use it to determine which elements can be quantified from a given spectrum. On a certified aluminum alloy, Al is recovered within \SI{0.9}{\percent} and six minor and trace elements (0.008--0.9\,wt\%) with relative errors of 11--101\,\si{\percent}, for a mean absolute log error (MALE) corresponding to $10^{\mathrm{MALE}} = 1.33$, against 4.6 and 6.4 for self-absorption-corrected and classical Boltzmann-plot CF-LIBS. On a NdFeB permanent magnet, for which no Stark data are available for the rare earths, Fe is recovered within \SI{14}{\percent} and Nd, Pr and Dy within \SI{15}{\percent}, while the sub-percent elements B, Co and Al are overestimated by factors of 2.5--9.9 ($10^{\mathrm{MALE}} = 2.0$, against 4.1 for the best Boltzmann-plot variant). To the best of our knowledge, this is the first calibration-free quantification of a rare-earth permanent magnet.

    \medskip
    \noindent\textbf{Keywords:} CF-LIBS $\cdot$ Inverse problems $\cdot$ Statistics $\cdot$ Rare-earth elements $\cdot$ Permanent magnet
\end{abstract}

\section{Introduction}\label{sec:introduction}

\begin{table*}[!t]
\centering
\caption{Comparison of calibration-free LIBS methodologies. BP: Boltzmann plot; SA: self-absorption; MC: Monte Carlo; RT: radiative transfer; COG: curve of growth. Although the simulated-annealing and Monte Carlo methods are also simulation-based, they are listed separately because their optimization strategies differ.}
    \label{tab:sota}
    \footnotesize
    \setlength{\tabcolsep}{4pt}
    \renewcommand{\arraystretch}{1.3}
    \begin{tabularx}{\textwidth}{@{}l *{5}{>{\hsize=0.86\hsize}X} >{\columncolor[gray]{0.92}\hsize=1.7\hsize}X@{}}
    \toprule
    & BP~\cite{ciucci_new_1999}
    & SA-corr.~\cite{bulajic_procedure_2002, sherbini_evaluation_2005, gornushkin_curve_1999}
    & Sim.-based~\cite{hermann-simulation, hermann_progress_2023, EGERLAND2026107635}
    & Sim.\ anneal.~\cite{hansen_modeling_2021}
    & MC-CF~\cite{gornushkin_extension_2018, gornushkin_intrinsic_2022}
    & \textbf{This work} \\
    \midrule
    Forward model
      & Optically thin
      & Thin + iterative correction
      & Full RT, 1--2 zones
      & Full RT
      & Full RT
      & \textbf{Full RT, single zone} \\
    \addlinespace[2pt]
        Stark data
      & Not used
      & Required, tied to $n_e$
      & Required, tied to $n_e$
      & Required, tied to $n_e$
      & Required, tied to $n_e$
      & \textbf{Optional: tied to $n_e$ where tabulated, estimated from data otherwise} \\
    \addlinespace[2pt]
    $n_e$ determination
      & Not needed
      & Independent measurement (e.g.\ H$\alpha$ line)
      & Stark widths
      & Stark widths
      & Stark widths
      & \textbf{Stark widths + Saha balance} \\
    \addlinespace[2pt]
    Line selection
      & Manual
      & Manual
      & Manual, curated
      & Manual, curated
      & Manual, curated
      & \textbf{Automatic, SNR + NIST matching} \\
    \addlinespace[2pt]
    Optimization
      & Per-species linear regression
      & Iterated regression, COG fits
      & Alternating, gradient descent
      & Stochastic, no guarantees
      & Random search, no guarantees
      & \textbf{Deterministic interior-point Gauss-Newton} \\
    \bottomrule
    \end{tabularx}
\end{table*}

Calibration-free laser-induced breakdown spectroscopy (CF-LIBS) aims to estimate the quantitative elemental composition of a material sample from its LIBS~\cite{palleschi_laser-induced_2025} spectra without recourse to calibration standards. Rather than comparing line intensities against calibrated references, CF-LIBS methods exploit the physics of laser-induced plasmas to extract compositional information directly from the spectral recording.

Under the assumption of local thermodynamic equilibrium (LTE), existing approaches fall into two broad families: \emph{Boltzmann-plot} methods and \emph{simulation-based} methods. When the plasma is \emph{optically thin}, the observed line intensity is proportional to the upper-level column density; the Boltzmann-plot method exploits this linearity to recover the plasma temperature and the elemental concentrations from a single spectrum~\cite{ciucci_new_1999}. Subsequent developments extend the method to correct for self-absorption~\cite{bulajic_procedure_2002, sherbini_evaluation_2005}, and curve-of-growth approaches operate within a comparable framework~\cite{gornushkin_curve_1999}. Recent work automates spectral pre-processing (baseline estimation and peak fitting) for high-throughput Boltzmann-plot analysis~\cite{matsumura_high-throughput_2024}, but line selection remains manual and the plasma is assumed optically thin. While these methods can perform well in favorable regimes, they accommodate a limited range of experimental conditions~\cite{tognoni_calibration-free_2010, poggialini_catching_2023} and are difficult to automate~\cite{hermann_progress_2023}. Critically, the optically thin assumption fails precisely for the strong resonance lines that carry the most compositional information.

Simulation-based methods instead recover concentrations and plasma parameters by fitting synthetically computed spectra to the recording, using a detailed forward model of plasma emission. This confers two advantages: the procedure is amenable to automation~\cite{hermann_progress_2023}, and it carries an intrinsic consistency check, since model adequacy can be judged by the agreement between computed and observed spectra~\cite{hermann-simulation}. Several challenges remain, however. The forward model is nonlinear, so finding the best-fitting spectrum is computationally costly. As a consequence, most reported procedures rely on heuristic global optimization such as simulated annealing~\cite{hansen_modeling_2021} or Monte Carlo search~\cite{gornushkin_extension_2018, gornushkin_intrinsic_2022}. Recent works~\cite{EGERLAND2026107635} introduce the use of gradient-based least-squares optimization, but validation on real, non-synthetic spectra is not reported, and the closure and positivity constraints are not imposed on the concentrations.

Existing simulation-based methods also require that every fitted line have known Stark-broadening parameters, which restricts line selection and limits deployability where such data are unreliable or unavailable~\cite{hermann_progress_2023}.

For both method families, error propagation in CF-LIBS has been studied, with special attention to the error induced by the \emph{closure condition} on the concentrations~\cite{taleb_measurement_2021}. For simulation-based methods, the sensitivity of the model to perturbations in its parameters has also been investigated~\cite{maali_error_2019}. However, to the best of our knowledge, no CF-LIBS method models the measurement statistics explicitly based on a   heteroscedastic noise model and uses the resulting likelihood as the fitting criterion.

Given their comprehensive modeling of the physical mechanisms behind plasma emission, their amenability to automation, and the intrinsic consistency check they provide, simulation-based methods offer the most promising avenue toward fast, reliable, and fully automatic standardless quantification. Their reliance on Stark-broadening parameters for every modeled line, however, remains a major obstacle. Stark data are difficult to source, and are missing altogether for many LIBS-relevant lines; for instance, neither the Kurucz~\cite{kurucz1995} nor the STARK-B~\cite{sahalbrechot2015} database provides Stark parameters for rare earths such as neodymium.

Building on our recent work on estimating line-profile mixture parameters from data~\cite{michelena_convergence_2025, michelena-icassp, michelena2026local}, we address this limitation with a flexible approach in which Stark widths are directly estimated from the measurement whenever database values are unavailable. We formulate quantification as model inversion within the framework of statistical estimation theory, specifically maximum likelihood estimation (MLE)~\cite{casella2024statistical},~\cite[Ch.~22]{mackay2003information}. This yields a principled quantification procedure that explicitly accounts for measurement uncertainty. Table~\ref{tab:sota} summarizes existing CF-LIBS methodologies and compares them with the proposed approach.

The maximum-likelihood viewpoint also provides a natural tool for studying quantification uncertainty through model sensitivity, as captured by the Fisher information matrix of the likelihood and the associated Cram\'er--Rao bound (CRB)~\cite{rao_information_1992}. In practice, bias from modeling error prevents the CRB from accurately predicting the dispersion of the estimates. We find, however, that it gives a reliable account of parameter identifiability: an element whose concentration has too large a CRB cannot be quantified, even if it is detectable in the measurement. This is especially relevant when Stark data are missing. A line without Stark data enters the model with its width as a free parameter, decoupled from the electron density. When few or none of the modeled lines have Stark data, the electron density is constrained essentially through the Saha equations alone, which makes it harder to estimate. The CRB then offers a direct test of whether the electron density remains identifiable from the measurement (Section~\ref{sec:identifiability}).

We evaluate our method on two reference samples of contrasting difficulty. The first, an aluminum alloy, is a favorable matrix: Al dominates the composition, and most lines, though self-absorbed, are well isolated and far from saturation. The second, a rare-earth permanent magnet, is substantially harder: its lanthanide-rich matrix produces extreme line density, many lines near the black-body limit, and stronger continuum emission. To the best of our knowledge, this is the first standardless quantification of a rare-earth magnet: previous LIBS studies all rely on reference samples, either through univariate calibration~\cite{liu2024nd_fe_b_libs,Castro2020Talanta}, single-sample and multi-energy calibration~\cite{elias2023nd_magnet_libs}, or supervised machine learning for composition~\cite{Zhou2024SAB}, grade classification~\cite{Chen2024JAAS} and magnetic properties~\cite{Chen2025JAAS}. For the aluminum alloy, our method recovers Al (97.7\,wt\%) within \SI{0.9}{\percent} and the six minor and trace elements (0.008--0.89\,wt\%) with relative errors of 11--101\,\si{\percent}, for $10^{\mathrm{MALE}} = 1.33$, where MALE is the mean absolute log error defined in~\eqref{eq:composition-deviation}. For the magnet, it recovers Fe (66.8\,wt\%) within \SI{14}{\percent} and the rare earths Nd, Pr and Dy (3.5--21.7\,wt\%) within \SI{15}{\percent}, while overestimating the sub-percent components B, Co and Al by factors of 2.5--9.9, for $10^{\mathrm{MALE}} = 2.01$.

\paragraph{Notation.} As a general rule, scalar quantities are denoted in plain letters ($v$) and vector quantities in boldface ($\bm v$). Bold capital letters denote matrices ($\bm U$). The transpose of a vector or a matrix is denoted by the symbol $\top$, i.e., the transpose of $\bm U$ is $\bm U^\top$. The derivative (Jacobian matrix) of a vector-valued function $\bm f$ with respect to a variable $\bm v$ is denoted $\partial_{\bm v} \bm f$.

\paragraph{Paper organization.} In Section~\ref{sec:physical-model}, we introduce the continuous physical model along with its discretization, as observed in practice by the spectrometer. In Section~\ref{sec:quantification}, we introduce the measurement noise model and detail the quantification method; Section~\ref{sec:identifiability} then discusses identifiability. Practical considerations relevant to CF-LIBS are outlined in Section~\ref{sec:practical-considerations}. The validation on real samples and the comparison across methods are presented in Section~\ref{sec:exp-validation}. Finally, concluding remarks and future research directions are given in Section~\ref{sec:conclusions}.

\section{Physical Model}\label{sec:physical-model}

\begin{figure*}[t]
    \centering
    \includegraphics[width=0.9\textwidth]{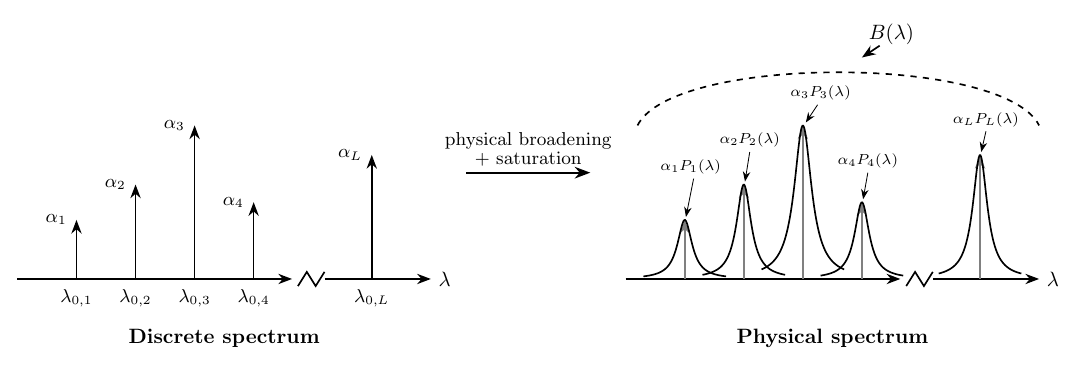}
    \caption{Illustration of the physical model. Left: discrete spectral lines, with wavelength-integrated optical depths $\alpha_j$~\eqref{eq:tau-line} located at the transition wavelengths $\lambda_{0,j}$. Right: the lines are broadened by the Stark effect into profiles $P_j(\lambda)$, and their amplitudes saturate at the black-body radiation level $B(\lambda)$~\eqref{eq:single-zone-plasma}.}
    \label{fig:physical-model}
\end{figure*}

The physical model of the radiated emission spectrum links the elemental concentrations to the spectral recording. It is therefore the crucial ingredient that makes standardless LIBS quantification possible. We commence by introducing the model as it is typically presented in the LIBS literature (see, for example, \cite{hermann-simulation, noll2012libs, hermann-book-chapter}), and proceed to recast this classical formulation into a form amenable to the optimization techniques we propose for quantification. The result is the \emph{vectorized model}~\eqref{eq:discrete-model}.

For a homogeneous plasma (\emph{i.e.}, a single emissive zone) in LTE, the analytical solution to the radiative transfer equation \cite{hermann-simulation} reads
\begin{equation}\label{eq:single-zone-plasma}
    I(\lambda) = B(\lambda)\bigl(1 - \exp(-\tau(\lambda))\bigr),
\end{equation}
where $B(\lambda)$ is the black-body spectral radiance at the plasma temperature $T$ and $\tau(\lambda) = \kappa(\lambda)\ell$ is the optical depth, with $\ell$ the path length through the plasma (its diameter) and $\kappa(\lambda)$ the absorption coefficient. The absorption coefficient combines line (bound--bound), bremsstrahlung (free--free), and free--bound contributions \cite[Sec.~10.2]{noll2012libs}:
\begin{equation}\label{eq:absorption-total}
    \kappa(\lambda) = \underbrace{\sum_{k,i}\kappa_{k,i}(\lambda)}_\text{line coefficients} + \underbrace{\vphantom{\sum_{k,i}} \kappa_\mathrm{ff}(\lambda) + \kappa_\mathrm{fb}(\lambda)}_\text{continuum}.
\end{equation}
The continuum terms $\kappa_\mathrm{ff}$ and $\kappa_\mathrm{fb}$ dominate the emission at early times; at the gate delays considered here, they are treated as an additive baseline, i.e., a smooth offset across the spectral range (see below). Compositional information is contained entirely in the line coefficients. For the $k \to i$ transition of ionization stage $z$ of species $s$, the line absorption coefficient is given by
\begin{equation}\label{eq:absorption-line}
    \kappa_{k,i}(\lambda) = \frac{\lambda_0^4}{8\pi c} \frac{g_k}{g_i} A_{k,i}
    \left(1 - \exp\left(\tfrac{-hc}{\lambda_0  k_B T} \right)\right)
    P_{k,i}(\lambda)\, n_{s,z}^{i},
\end{equation}
where $\lambda_0$ is the line center, $g_k$ and $g_i$ are the upper- and lower-level degeneracies, respectively, $A_{k,i}$ is the Einstein coefficient for spontaneous emission, $h$, $c$ and $k_B$ are the Planck constant, the speed of light and the Boltzmann constant, and $n_{s,z}^{i}$ is the lower-level population density. $P_{k,i}(\lambda)$ denotes the line profile, here taken as a Lorentzian profile with full width at half maximum $\gamma_{k,i}$, centered at $\lambda_0$ and normalized so that $\int_{-\infty}^\infty P_{k,i}(\lambda)\,\mathrm{d}\lambda = 1$.

\begin{rmk}[Stark shift]
    The Stark-effect may produce a shift in the observed line profile. This shift is not included in the model described in this section. Instead, we account for it in the line identification/selection process described in Section~\ref{sec:practical-considerations}.
\end{rmk}

The lower-level density follows from the Boltzmann distribution:
\begin{equation}
    n_{s,z}^{i} = g_i \frac{\exp(-E_i/k_BT)}{U_{s,z}(T)}\, n_{s,z},
\end{equation}
where $E_i$ is the energy of the lower level, $U_{s,z}(T)$ is the partition function, and $n_{s,z}$ is the number density of species $s$ in ionization stage $z$. The densities of the successive ionization stages of species $s$ satisfy the Saha balance equations
\begin{equation}\label{eq:saha}
    \frac{n_{s,z+1} n_e}{n_{s,z}} = 2\left( \frac{2 \pi m_e k_B T}{h^2} \right)^{3/2} \frac{U_{s,z+1}(T)}{U_{s,z}(T)}
    \exp \left( -\frac{E_{s,z}^\mathrm{ion}}{k_B T}\right),
\end{equation}
where $n_e$ denotes the electron density and $E_{s,z}^\mathrm{ion}$ the ionization energy of species $s$ at stage $z$.

The Saha equations can be solved explicitly as follows: write the fraction of species $s$ residing in ionization stage $z$ as
\begin{equation}
    \psi_{s,z}(T,n_e) = \frac{n_{s,z}}{\sum_{k} n_{s,k}}.
\end{equation}
Chaining the Saha relations~\eqref{eq:saha} across stages gives this fraction in closed form,
\begin{equation}\label{eq:saha2}
  \psi_{s,z} = \frac{n_e^{N_s - z}\phi_{s,z}} {\sum_{k=0}^{N_s} n_e^{N_s-k}\phi_{s,k}}, \quad \phi_{s,z} = \prod_{k=1}^{z} R_{s,k}, \quad \phi_{s,0} = 1,
\end{equation}
where the $T$ and $n_e$ arguments have been omitted for brevity, $N_s$ is the highest ionization stage of species $s$ included in the model, and $R_{s,k}$ is the right-hand side of \eqref{eq:saha} written for $z=k-1$.

The elemental concentration $c_s$ of species $s$ is
\begin{equation}
    \label{eq:saha-concs}
    c_s = \frac{\sum_z n_{s,z}}{n_\mathrm{tot}}, \quad \mathrm{with} \quad n_\mathrm{tot} = \sum_{s,z} n_{s,z}.
\end{equation}
The concentrations are subject to the \emph{closure constraint} $\sum_s c_s = 1$.
In the herein considered model, charge neutrality~\cite[Eq.~10.7]{noll2012libs} is not imposed, since it holds only if every electron donor, including the ambient gas, is included in the model.

\begin{table*}[t]
\centering
    \caption{Continuous quantities and their discrete counterparts. The apparatus grid samples the continuous spectrum at $N$ distinct wavelengths. Similarly, the convolution grid used to compute~\eqref{eq:K-matrix} contains $N_c$ distinct wavelengths.}
    \label{tab:discrete}
    \small
    \begin{tabular}{@{}llll@{}}
    \toprule
        Quantity & Continuous & Discrete & Size \\
    \midrule
        Radiated line spectrum    & $I_\mathrm{line}(\lambda)$     & $\bm I_\mathrm{line}$ & $N_c$ \\
        Instrumental broadening   & $K_{\sigma(\lambda)}(\lambda - \lambda')$ & $\bm K$ & $N \times N_c$ \\
        Transfer function         & $\xi(\lambda)$                 & $\bm\Xi$ & $N \times N$ \\
        Apparatus response        & $\xi(\lambda)\!\int\! K_{\sigma(\lambda)}(\lambda-\lambda')\,(\cdot)\,\mathrm{d}\lambda'$ & $\bm G = \bm\Xi\bm K$ & $N \times N_c$ \\
        Baseline                  & $b_c(\lambda)$                 & $\bm b_c$ & $N$ \\
        Recorded spectrum         & $\mu(\lambda)$                 & $\bm\mu = \bm G\bm I_\mathrm{line} + \bm b_c$ & $N$ \\
    \bottomrule
    \end{tabular}
\end{table*}

\paragraph{From line emission to radiated spectrum.} We now consider the spectrum obtained by summing the contributions of all spectral lines. We index the $L$ modeled transitions (lines) by $j \in \{1,\dots,L\}$, where each index $j$ corresponds to a unique transition $k \to i$. The species and ionization stage associated with line $j$ are denoted by $s(j)$ and $z(j)$, respectively.

As illustrated in Fig.~\ref{fig:physical-model}, the line absorption coefficient consists of a set of amplitudes located at the transition wavelengths; after Stark broadening and black-body radiation saturation, these lines give rise to the \emph{radiated spectrum}. Equations \eqref{eq:absorption-line}--\eqref{eq:saha-concs} can then be rearranged to express the radiated spectrum $I(\lambda)$ as a function of the elemental concentrations. We further assume that the continuum coefficients are small enough to be treated as an additive contribution (via linearization of the exponential function in~\eqref{eq:single-zone-plasma}).

Define the \emph{cross-section} coefficient $\beta_j(T)$, which collects the atomic constants and the Boltzmann factor of line $j$:
\begin{equation}
  \beta_j(T) = \frac{\lambda_{0,j}^4}{8\pi c} g_{k_j} A_{k_j i_j} \frac{\exp(-E_{i_j}/k_B T)}{U_{s(j),z(j)}(T)}
  \left(1 - \exp\left(\frac{-hc}{\lambda_{0,j}  k_B T} \right) \right).
\end{equation}
The wavelength-integrated optical depth of the $j$-th transition is then
\begin{equation}\label{eq:tau-line}
  \alpha_j = \ell  n_\mathrm{tot} \beta_j(T) \psi_{s(j),z(j)}(T, n_e)
  c_{s(j)},
\end{equation}
and, denoting by $P_j$ the line profile of transition $j$, the optical depth of the line spectrum is
\begin{equation}
    \tau_\mathrm{line}(\lambda) = \ell \sum_{k,i} \kappa_{k,i}(\lambda) = \sum_{j=1}^L \alpha_j P_{j}(\lambda).
\end{equation}
Finally, by~\eqref{eq:single-zone-plasma}, the continuous radiated line spectrum is
\begin{equation}
    I_\mathrm{line}(\lambda) = B(\lambda)\left(1 - \exp\left( -\tau_\mathrm{line}(\lambda)  \right)\right).
\end{equation}

 \paragraph{Apparatus response.} Recording the radiated spectrum $I_\mathrm{line}(\lambda)$ with a spectrometer yields the \emph{recorded spectrum} $\mu(\lambda)$, which is shaped by the response of the measurement apparatus. We decompose this response into two components: the transfer function and the instrumental resolution. The transfer function $0 < \xi(\lambda) < 1$ is a smooth, wavelength-dependent weighting that accounts for the spectral efficiency of the collection optics, grating and detector, and it is known from an intensity calibration. The finite resolution acts as a wavelength-dependent broadening of every line. The recorded spectrum then reads
\begin{equation}\label{eq:observed-spectrum}
    \mu(\lambda) = \xi(\lambda) \int_{-\infty}^{\infty} K_{\sigma(\lambda)}(\lambda - \lambda')\, I_\mathrm{line}(\lambda')\, \mathrm{d}\lambda' + b_c(\lambda),
\end{equation}
where $b_c(\lambda)$ is the baseline, which collects the continuum emission as recorded by the apparatus, and $K_{\sigma}$ is the instrumental profile, here taken as a unit-area Gaussian with standard deviation $\sigma$. Its full width at half maximum, $\lambda/R$, is set by the resolving power $R$ of the spectrometer, so that $\sigma(\lambda) = \lambda / (2\sqrt{2\ln 2}\, R)$.

\paragraph{Discretization.} A recorded spectrum is, by nature, a discrete signal: it consists of $N$ values $\mu_n = \mu(\lambda_n)$ taken on the \emph{apparatus grid} $\lambda_\mathrm{min} = \lambda_1 < \lambda_2 < \dots < \lambda_N = \lambda_\mathrm{max}$, which we arrange into a vector $\bm\mu$ of length $N$. To compute synthetic spectra, physical quantities are evaluated on a \emph{convolution grid} $\lambda_1' < \dots < \lambda_{N_c}'$, with $N_c > N$, fine enough to resolve the narrowest Lorentzian profile.

The radiated line spectrum is discretized on the convolution grid into a vector of length $N_c$:
\begin{equation}
    \bm I_\mathrm{line} = [B(\lambda'_1)(1 - e^{-\tau_\mathrm{line}(\lambda'_1)}), \cdots, B(\lambda'_{N_c})(1 - e^{-\tau_\mathrm{line}(\lambda'_{N_c})})]^\top.
\end{equation}
The integral in~\eqref{eq:observed-spectrum} is discretized using a quadrature rule, yielding the $N \times N_c$ broadening matrix $\bm K$ with entries
\begin{equation}\label{eq:K-matrix}
    K_{nm} = K_{\sigma(\lambda_n)}(\lambda_n - \lambda_m')\, \Delta\lambda_m', \quad
    \begin{cases}
        n \in \{1, \dots, N\}, \\
        m \in \{1, \dots, N_c\},
    \end{cases}
\end{equation}
where $\Delta\lambda_m'$ is the convolution grid spacing. The integral operation $f(\lambda) \mapsto \int_{-\infty}^{\infty} K_{\sigma(\lambda)}(\lambda - \lambda') f(\lambda')\,\mathrm{d}\lambda'$ is thereby approximated by the matrix-vector product $\bm f \mapsto \bm K \bm f$. The transfer function is then evaluated on the apparatus grid and assembled into the diagonal matrix $\bm\Xi = \operatorname{diag}\bigl(\xi(\lambda_1), \dots, \xi(\lambda_N)\bigr)$. Its product with the broadening matrix defines the apparatus response operator
\begin{equation}\label{eq:G-matrix}
    \bm G = \bm\Xi \bm K,
\end{equation}
an $N \times N_c$ matrix that maps quantities on the convolution grid to the apparatus grid. Finally, the baseline is modeled as a vector over the apparatus grid $\bm b_c = [b_c(\lambda_n)]_{n=1}^N$,\footnote{The baseline is also affected by the apparatus' response $\bm G$, but it is directly estimated from the recorded spectrum.} and is estimated in a preprocessing step using a Whittaker smoother~\cite{whittaker-baseline}.

The fully assembled discrete forward model can be written in compact vector form as
\begin{equation}\label{eq:discrete-model}
    \boxed{\bm \mu = \bm G \bm I_\mathrm{line}  + \bm b_c}
\end{equation}
Table~\ref{tab:discrete} summarizes the continuous quantities and their discrete counterparts.

\section{Quantification Through Inversion}\label{sec:quantification}

The physical model introduced above (often called the \emph{forward model}) enables rapid computation of emission spectra from plasma parameters and elemental concentrations. Quantification reverses this workflow: from a measured spectrum, we estimate the parameters that optimize the fit between the measurements and the spectrum provided by the physical model. This estimation problem is called \emph{inversion}. Within the proposed formulation, the agreement between model and measurements is quantified by the \emph{likelihood}~\cite[Sec.~6.3]{casella2024statistical}, i.e., the probability (density) of the observed spectrum, viewed as a function of the parameter set under the assumed noise model. The likelihood thus accounts explicitly for measurement noise, whose statistical model is calibrated experimentally. This section defines the unknown parameters, specifies the noise model, derives the corresponding inversion criterion, and outlines the algorithmic approach used to perform the inversion.

\paragraph{Unknown parameters.} Per Section~\ref{sec:physical-model}, the plasma parameters needed to compute~\eqref{eq:discrete-model} are the plasma temperature $T$, the electron density $n_e$, the total atomic density $n_\mathrm{tot}$ and the path length $\ell$. The path length $\ell$ and the total atomic density $n_\mathrm{tot}$ together set the scale of the measurement; since they enter the model only through their product in~\eqref{eq:tau-line}, they cannot be ascertained separately. The pair is therefore parameterized through the product $\eta_\mathrm{tot} = \ell n_\mathrm{tot}$.

We denote the number of elemental species by $S\geq1$. The vector $\bm c$ collects the $S$ elemental concentrations $c_s$ of the species defined in~\eqref{eq:saha-concs}.

Conventionally, the $j$-th Stark width is tied to the electron density through the relation $\gamma_j = w_j (n_e/n_\mathrm{ref})$, where $n_\mathrm{ref}$ is a reference electron density and $w_j$ is a database \emph{Stark parameter}. However, Stark parameters are not available for all emission lines, and restricting the fit to lines for which they are tabulated drastically limits the number of lines that can be included in the model. We therefore adopt a \emph{hybrid} parameterization. Lines with a known Stark parameter keep the conventional relation, so their widths are determined by $n_e$. The widths of the remaining $L'$ lines are treated as free unknowns and collected into a vector $\bm\gamma$. Thus, no line needs to be excluded for lack of a Stark parameter, which significantly increases the number of observed emission lines that can be included in the modeled spectrum. All problem unknowns are then collected into
\begin{equation}
    \label{eq:unknowns}
    \bm \theta = (T, n_e, \eta_\mathrm{tot}, \bm \gamma, \bm c),
\end{equation}
a full parameter vector with $N_p = 3 + L' + S$ entries, the last $S$ of which are subject to the closure constraint $\sum_s c_s = 1$. The discrete spectrum model~\eqref{eq:discrete-model} is then denoted by $\bm\mu(\bm\theta)$, and the optimization problem is to estimate the parameters $\hat{\bm\theta}$ that best fit the model $\bm\mu(\hat{\bm\theta})$ to the measured spectrum.

In the case where no observed line has a tabulated Stark parameter ($L' = L$), line broadening no longer informs the electron density. It is then determined by the relative intensities of lines from successive ionization stages, through the Saha equations~\eqref{eq:saha}--\eqref{eq:saha2}. Section~\ref{sec:identifiability} shows how to assess, for a given spectrum, whether $n_e$ can still be measured in this regime.

\begin{figure*}[!t]
    \centering
    \begin{tikzpicture}

    \node (toprightimg) at (0,0)
        {\includegraphics[width=0.45\textwidth]{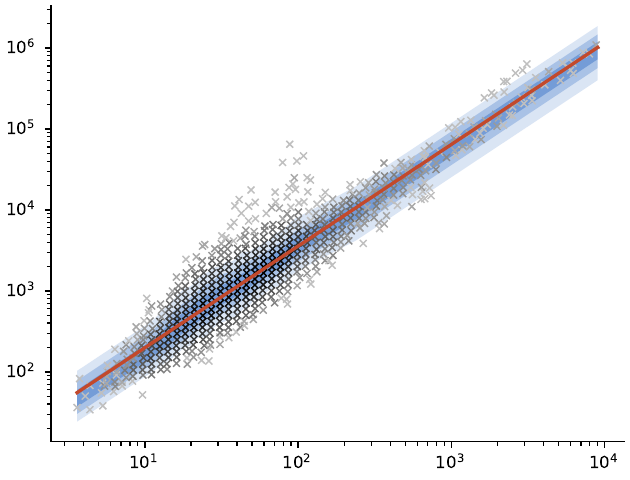}};
    \node[left=2pt of toprightimg, rotate=90, anchor=south, font=\small]
        {$\sigma^2$};
    \node[below=1pt of toprightimg, font=\small]{$\mu$};
    \node (bottomrightimg) [right=of toprightimg]
        {\includegraphics[width=0.45\textwidth]{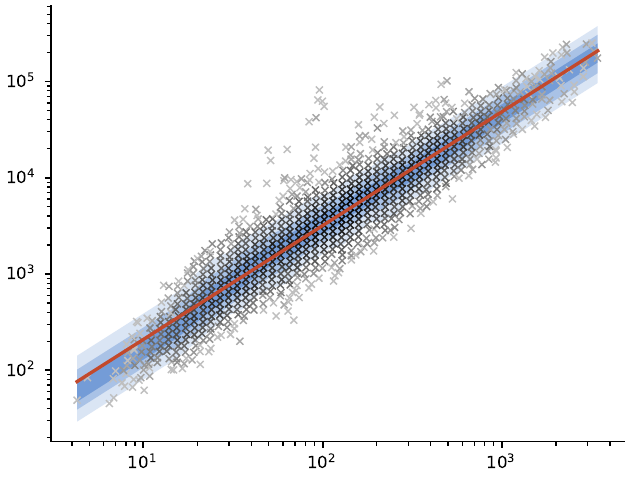}};

    \node[left=2pt of bottomrightimg, rotate=90, anchor=south, font=\small] {$\sigma^2$};
    \node[below=1pt of bottomrightimg, font=\small] {$\mu$};

    \end{tikzpicture}
    \caption{Detector/measurement noise-model calibration from 25 shots in an argon atmosphere for the two material samples treated in this article. Left: aluminum sample; right: rare-earth magnet sample (Section~\ref{sec:exp-validation}). Each cross is a detector pixel (apparatus grid wavelength), represented by its mean $\mu$ and its variance $\sigma^2$ across the 25 shots. The red line is the fitted variance model $\log(\sigma_n^2) = \log(g) + \beta \log(\mu_n)$, cf.~\eqref{eq:data-law}. Pixels are binned on a regular grid in the $(\log\mu, \log\sigma^2)$ plane and shaded by the number of pixels falling in each cell, from light grey (few) to black (many). The shaded ribbons give the central $50\%$, $80\%$ and $95\%$ of the measured scatter about the fitted model.}
    \label{fig:noise-model}
\end{figure*}

\paragraph{Measurement noise.} A common technique to improve the signal-to-noise ratio in spectral recordings is to repeat a predetermined \emph{shot sequence} across a grid of \emph{shot sites} over the surface of the sample. For CCD detectors, the variability of photon counts (intensity) over a single shot sequence follows a gain-scaled Poisson distribution~\cite{robertson_spectroscopic_2021, oxford_instruments_ccd}, whose variance is proportional to the mean of the intensity. Furthermore, we found that the additional variance due to plasma variability across shot sites is well captured by a power law of the mean. In short, we model the measurement $y_n$ at the $n$-th wavelength of the apparatus grid as
\begin{equation}\label{eq:data-law}
  y_n \sim \mathcal{N}\left( \mu_n, g\mu_n^\beta \right).
\end{equation}
The first parameter $g$ is the gain, and it sets the overall noise level. The second parameter $1 \leq \beta \leq 2$ captures the heteroskedasticity of the noise, that is, how the variance grows with the signal. Pure shot noise corresponds to $\beta = 1$ and pure shot-to-shot plasma variability to $\beta = 2$, so intermediate values of $\beta$ reflect a mixture of the two.

Noise parameters $g$ and $\beta$ are calibrated from data by computing the per-pixel mean $\mu_n$ and variance $\sigma_n^2$ across shots, and fitting $\log(\sigma_n^2) = \log(g) + \beta \log(\mu_n)$ by linear least squares. Figure~\ref{fig:noise-model} illustrates the noise model in the log-transformed units used for calibration. The calibration is performed across 25 shots in an argon atmosphere, using about 21\,000 pixels in the \SIrange{200}{800}{\nano\metre} band. The fitted noise parameters are $(g=11.01, \beta=1.25)$ and $(g=13.61, \beta=1.18)$ for the aluminum and rare-earth magnet samples, respectively, with goodness-of-fit coefficients of $0.82$ and $0.90$, respectively.

\paragraph{Criterion.} We fit our model~\eqref{eq:discrete-model} to the shot-averaged measured spectrum, whose $n$-th entry, corresponding to the measurement at the $n$-th wavelength in the apparatus grid, is denoted $\bar y_n$. Averaging $N_\mathrm{shots}$ independent shots divides the variance by $N_\mathrm{shots}$, so that $\bar y_n \sim \mathcal N(\mu_n, g\mu_n^\beta/N_\mathrm{shots})$. Quantification is then carried out by minimizing the negative log-likelihood (up to an additive constant)
\begin{equation}\label{eq:mle-loss}
    \mathcal{L}(\bm \theta) = \tfrac{1}{2} \sum_{n=1}^N \left( N_\mathrm{shots}\frac{(\bar y_n - \mu_n(\bm \theta))^2}{g \mu_n(\bm \theta)^\beta} + \beta \log(\mu_n(\bm \theta)) \right),
\end{equation}
where the concentrations $c_s$ contained in $\bm\theta$ are subject to the positivity and closure constraints
\begin{equation}
    \label{eq:closure}
    c_s \geq 0 \text{ for all } s \in \{1, \dots, S\} \text{ and } \sum_{s=1}^S c_s = 1.
\end{equation}

The first term in~\eqref{eq:mle-loss} is a variance-normalized data misfit: the squared residuals are weighted by the inverse variance predicted by the calibrated noise model, so that wavelengths with larger expected fluctuations (typically those with higher intensity) do not unduly dominate the fit. The second term originates from the normalization constant of the Gaussian likelihood with signal-dependent variance; it discourages solutions that would artificially increase $\bm\mu(\bm\theta)$ to reduce the residual term through an inflated denominator.

Since minimizing~\eqref{eq:mle-loss} amounts to maximum likelihood estimation, we refer to our method as \emph{MLE CF-LIBS}.

\begin{figure*}[t]
  \centering
  \begin{tikzpicture}[
      panel/.style = {inner sep=0pt, outer sep=0pt, anchor=center},
      ylab/.style  = {font=\small, rotate=90, anchor=south},
    ]
    \newlength{\wTern}\setlength{\wTern}{0.3\textwidth}
    \newlength{\wAgre}\setlength{\wAgre}{0.55\textwidth}

    \newcommand{\tern}[1]{%
      $\vcenter{\hbox{\raisebox{10mm}{\rotatebox{90}{\small $\mathrm{Iteration}=#1$}}}}$%
      \hspace{1mm}%
      $\vcenter{\hbox{\includegraphics[width=\wTern]{figures/ternary_iter=#1_fendy}}}$}

    \matrix (m) [matrix of nodes, nodes={panel}, column sep=8mm, row sep=-8mm] {
      \tern{0}  & \includegraphics[width=\wAgre]{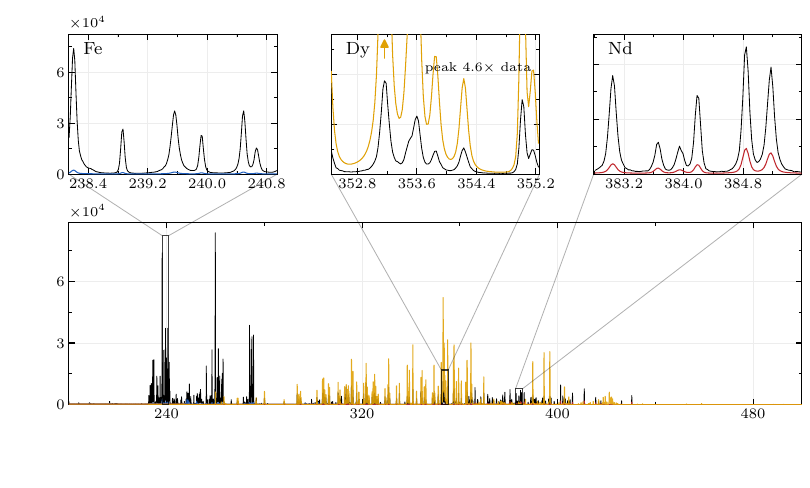}  \\
      \tern{1} & \includegraphics[width=\wAgre]{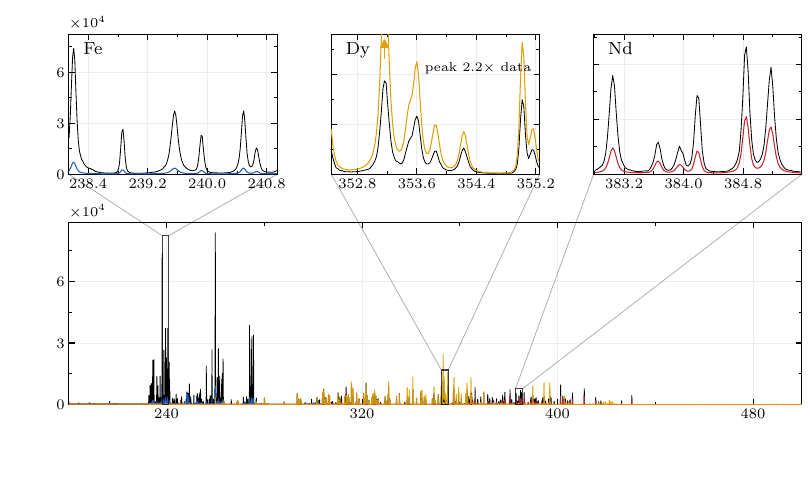} \\
      \tern{12} & \includegraphics[width=\wAgre]{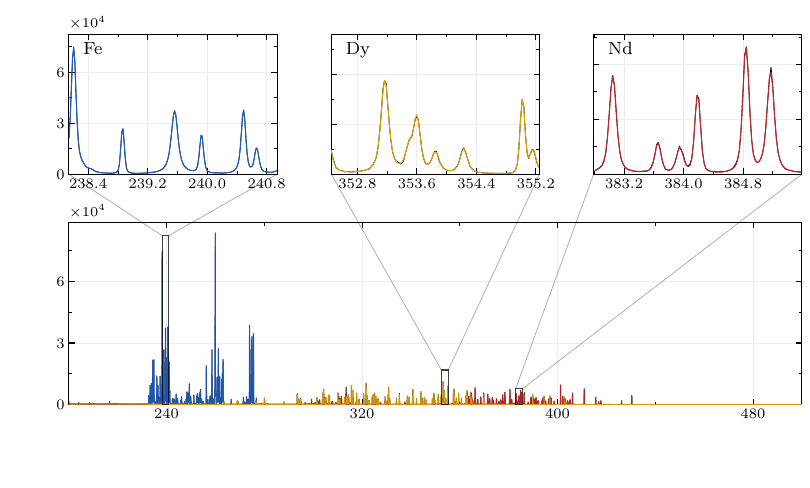} \\
    };

    \foreach \r in {1,2,3}
      \node[ylab, left=0.5mm of m-\r-2.west, xshift=15mm] {Intensity (a.u.)};

    \node[font=\small, below=-6mm of m-3-2.south, xshift=5mm] {wavelength $\lambda$ (nm)};

    \node[panel, anchor=north, below=-10mm of m-3-1.south, xshift=1mm] (cb)
      {\includegraphics[width=0.85\wTern]{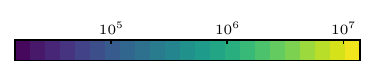}};

    \node[font=\small, left=1mm of cb.west, yshift=-2mm] {$\mathcal{L}(\bm{\theta})$};

    \node[panel, above=of m-1-1.north, xshift=3mm, yshift=-8.7mm]
      {\includegraphics[width=1.35\wTern]{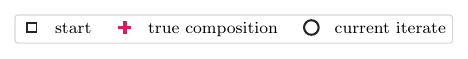}};

    \node[panel, above=of m-1-2.north, xshift=3mm, yshift=-10mm]
      {\includegraphics[width=\wAgre]{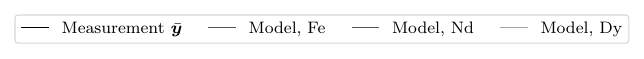}};

  \end{tikzpicture}
  \caption{Maximum-likelihood recovery of a synthetic Fe/Nd/Dy composition. Synthetic spectrum generated according to~\eqref{eq:discrete-model} at $T=\SI{1.0}{\electronvolt}$, $n_e=\SI{e17}{\per\cubic\centi\metre}$, $\eta_\mathrm{tot}=\SI{1}{\per\square\nano\metre}$, $c_\mathrm{Fe}=0.50$, $c_\mathrm{Nd} = 0.30$ and $c_\mathrm{Dy} = 0.20$. Rows correspond to iterations 0, 1 and 12. \emph{Left column:} interior-point iterates on the concentration simplex, overlaid on $\mathcal{L}(\bm\theta)$~\eqref{eq:mle-loss} evaluated at the current iterate of plasma parameters, with the Stark widths held at their true values. \emph{Right column:} computed spectrum at the current iterate overlaid on the measurement, with insets detailing a spectral window for each elemental species. The inversion converges in 86 iterations to within $0.35\%$ relative error on every concentration.}
  \label{fig:mle-simplex-convergence}
\end{figure*}

\paragraph{Inversion method.} Minimizing the objective~\eqref{eq:mle-loss} requires methods suited to the problem structure. In particular, the model~\eqref{eq:discrete-model} depends nonlinearly on the parameter $\bm \theta$. Additionally, the predicted variance $g \mu_n (\bm \theta)^\beta$ changes with each candidate parameter, so the weights of the residuals in~\eqref{eq:mle-loss} change along with the estimate: the objective is effectively \emph{reweighted}. Finally, the concentrations are subject to the closure and positivity constraints~\eqref{eq:closure}. We combine two techniques to address these difficulties.

First, the parameter dependence of the variance is subdued by \emph{iteratively reweighted least squares} (IRLS)~\cite{del_pino_irls}. Starting from an initial parameter estimate (see Section~\ref{sec:practical-considerations}), the \emph{weights} $w_n = 1/(g \mu_n(\bm \theta)^{\beta})$ are held fixed at their current value, the resulting weighted least-squares problem is minimized, and the new estimate is used to update the weights. This makes each fit tractable.

Second, the minimization at each IRLS step is solved with an \emph{interior-point Newton method}~\cite[Sec.~19.2]{nocedal_numerical_2006},~\cite{ipopt_imp}, which enforces the closure and positivity constraints on the concentrations at every iteration. Newton-type methods use \emph{gradient information}, which we supply through the Jacobian $\bm J(\bm\theta) = \partial_{\bm\theta}\bm\mu(\bm\theta)$; this exploits the fact that the model is continuously differentiable with respect to its parameters. Using gradient information, the method takes informed steps towards a minimum rather than exploring the parameter space blindly, which substantially reduces the number of model evaluations needed to converge.

\paragraph{Synthetic spectrum illustration.} To illustrate the convergence behavior of our method, we construct a toy synthetic spectrum composed of $50\%$ Fe, $30\%$ Nd and $20\%$ Dy, with a plasma configuration of $T = 1$~eV, $n_e = 10^{17}$~cm$^{-3}$ and $\eta_\mathrm{tot} = 1$~nm$^{-2}$. For each of the ionization stages Fe\,I--III, Nd\,I--II and Dy\,I--II, the 100 strongest transitions are taken from the NIST database~\cite{kramida_nist_2025}. Their Stark widths are drawn at random between $10^{-2}$~nm and $10^{-1}$~nm and kept fixed during the optimization.

Measurements are constructed according to the model~\eqref{eq:discrete-model}, with an added optical depth corresponding to a synthetic continuum given by $\tau_\mathrm{cont}(\lambda) = \alpha_\mathrm{cont}(\lambda_\mathrm{ref}/\lambda)^2$, with $\alpha_\mathrm{cont}$ and $\lambda_\mathrm{ref}$ fixed parameters set to $10^{-4}$ and $350$~nm, respectively. The resolving power is set to $R=5100$ and the transfer function to $\xi(\lambda) = 1$. A total of 25 shots are generated and corrupted with noise according to~\eqref{eq:data-law}, with noise parameters $(g=13.61, \beta=1.18)$.

The model~\eqref{eq:discrete-model} is then fitted by minimizing the objective~\eqref{eq:mle-loss} with a single IRLS iteration, with weights fixed to $w_n = 1/(g \bar{y}_n^\beta)$. The concentrations are initialized at $c_\mathrm{Fe} = c_\mathrm{Nd} = 0.05$ and $c_\mathrm{Dy} = 0.90$. The plasma parameters are initialized at $T = 0.7$~eV, $n_e=2.5 \cdot 10^{16}$~cm$^{-3}$ and $\eta_\mathrm{tot} = 2.7$~nm$^{-2}$. The optimization takes a total of 86 interior-point Newton iterations to converge, taking the objective from $\mathcal{L}(\bm\theta_\mathrm{init}) = 1.125 \cdot 10^{7}$ to $\mathcal{L}(\bm\theta_\mathrm{final}) = 1.417 \cdot 10^{4}$. The method recovers concentrations $c_\mathrm{Fe} = 0.501$, $c_\mathrm{Nd} = 0.299$ and $c_\mathrm{Dy} = 0.199$ and plasma parameters $T = 0.999$~eV, $n_e=9.906 \cdot 10^{16}$~cm$^{-3}$ and $\eta_\mathrm{tot} = 1.000$~nm$^{-2}$. Overall, the largest relative reconstruction error is only $0.940\%$, on the electron density.

Figure~\ref{fig:mle-simplex-convergence} illustrates the method. Rows correspond to iterations 0, 1 and 12. The right column compares the synthetic measurement (in black) with the spectrum computed at the current estimate (in color). The left column shows the ternary diagram of admissible concentrations, colored by the negative log-likelihood $\mathcal{L}(\bm\theta)$ evaluated at the current plasma parameters. The white arrows trace the path of the concentration estimate, with the arrowhead marking the current iterate and the red cross marking the ground truth.

The left column shows how strongly concentration and plasma parameters are coupled. At iteration~0, the plasma parameters are far from their true values. The negative log-likelihood is then nearly flat across concentrations, and its minimum is offset from the ground truth. As the plasma parameters converge, the landscape sharpens around the true composition, and the predicted spectrum comes to match the measurement.

\section{Identifiability}\label{sec:identifiability}

Identifiability concerns whether the observed data pin down the parameter vector $\bm\theta$ uniquely: does there exist another parameter $\bm\theta' \neq \bm\theta$ that yields the same distribution over observations~\cite[Def.~3]{rothenberg}? If such a $\bm\theta'$ exists, then even the most advanced algorithm cannot distinguish between the two. This conceptual issue, along with its quantitative counterpart (\textit{``with what accuracy can $\bm\theta$ be inferred?''}), can be addressed using a single tool: the \emph{Fisher information matrix}. For the model~\eqref{eq:discrete-model} under the noise model~\eqref{eq:data-law}, the Fisher matrix is given by
\begin{equation}\label{eq:fisher}
  \bm F(\bm\theta) = \bm J(\bm\theta)^\top \bm D(\bm\theta) \bm J(\bm\theta),
\end{equation}
where $\bm J(\bm\theta)$ is the Jacobian introduced in Section~\ref{sec:quantification} and $\bm D(\bm\theta)$ is a diagonal $N \times N$ matrix whose $n$-th diagonal entry is given by
\begin{equation}
    D_n (\bm \theta) = \frac{N_\mathrm{shots}}{g \mu_n(\bm \theta)^\beta}  + \frac{\beta^2}{2 \mu_n(\bm \theta)^2}.
\end{equation}
By accounting simultaneously for the sensitivity of the model to its parameters (Jacobian term) and the measurement statistics ($\bm D(\bm \theta)$ term), the Fisher matrix directly measures how sensitive the distribution of the observations is with respect to each parameter.

The parameter vector $\bm\theta$ is \emph{locally identifiable} if and only if $\bm F(\bm\theta)$ is invertible~\cite[Thm.~1]{rothenberg}. Rank deficiency of $\bm F(\bm\theta)$ corresponds to directions in parameter space along which a perturbation leaves the computed spectrum unchanged (to first order); the corresponding parameter combinations are \emph{unidentifiable}.

Quantitatively, \emph{any} unbiased estimator $\hat{\bm\theta}$ satisfies the \emph{Cram\'er--Rao bound (CRB)}~\cite{rao_information_1992}. The variance of each estimated parameter is bounded below by the corresponding diagonal entry of the inverse Fisher matrix: for the $i$-th parameter,
\begin{equation}\label{eq:classical-crb}
    \operatorname{Var}(\hat{\bm \theta}_i) \geq [ \bm F(\bm \theta)^{-1}]_{i,i}.
\end{equation}

The CRB~\eqref{eq:classical-crb} is \emph{algorithm-independent} and arises solely as a property of the experiment (spectral range, resolution of the spectrometer, gate delay, noise level, etc.) and of the forward model, not of the method employed to find $\hat{\bm \theta}$. The CRB is therefore a statistical limit set by the experimental setup: better algorithms may produce better approximations of $\bm\theta$, but the best achievable performance is set by the CRB, which can only be improved by better measurements.

\begin{rmk}
    It is important to note that the CRB bounds the variance of \emph{unbiased estimators} under the assumption that the model perfectly represents the data. Since any physical model is only approximate, the CRB does not, strictly speaking, bound the actual estimation error. It is nonetheless a valuable statistical diagnostic tool, as it correctly captures model sensitivities.
\end{rmk}

\paragraph{Imposing the closure constraint.} In the CF-LIBS setting the parameter is subject to the closure and positivity constraints on the concentrations~\eqref{eq:closure}. The \emph{constrained CRB}~\cite{stoica-crb, constrained-crb} uses a modified Fisher matrix to account for this. Inequality constraints that are inactive at $\bm\theta$, such as positivity of the non-zero concentrations, leave the bound unchanged~\cite{constrained-crb}; the closure constraint, on the other hand, is expressed as the equality constraint
\begin{equation}\label{eq:closure-implicit}
  h(\bm\theta) = \sum_{s=1}^S c_s - 1 = 0.
\end{equation}
The constrained CRB projects the Fisher matrix~\eqref{eq:fisher} onto the tangent space of the constraint set~\eqref{eq:closure-implicit}. Let $\bm U$ be a matrix whose columns form an orthonormal basis of the null space\footnote{The set of vectors that the matrix maps to $\bm 0$.} of the $1 \times N_p$ matrix
\begin{equation}\label{eq:nullspace-constraint}
    \partial_{\bm\theta} h(\bm\theta) = \begin{bmatrix}
        \bm 0_{N_p - S}^\top & \bm 1_S^\top
    \end{bmatrix}.
\end{equation}
The constrained CRB for the $i$-th parameter then reads
\begin{equation}\label{eq:constrained-crb}
  \operatorname{Var}(\hat{\bm\theta}_i) \geq [\bm U \bigl(\bm U^\top \bm F(\bm\theta)\, \bm U\bigr)^{-1} \bm U^\top]_{i,i}.
\end{equation}
Identifiability on the constraint set requires only invertibility of the projected matrix $\bm U^\top \bm F (\bm\theta) \bm U$~\cite[Thm.~2]{rothenberg}. While the unconstrained Fisher matrix may be singular, as is often the case in CF-LIBS, the parameters can become identifiable once the closure constraint is imposed. For instance, since $\eta_\mathrm{tot}$ and the concentrations enter~\eqref{eq:tau-line} only through their product, scaling $\bm c$ up and $\eta_\mathrm{tot}$ down by the same factor leaves the spectrum unchanged; the closure constraint removes this degeneracy.

\paragraph{Practical use of the CRB.} In the context of LIBS quantification, the CRB serves as a diagnostic tool. An element may be present in a sample, yet \emph{unquantifiable}, in the sense that the model is so insensitive to its concentration that the CRB is too large for any estimate to be meaningful.

When reference values are available, one may fix the concentrations at their certified values, optimize only the plasma parameters, and evaluate the CRB at the resulting parameter vector.

When nothing is known about the sample, the CRB can instead be evaluated at the estimated parameter vector. Since the CRB serves here as a measure of sensitivity rather than an exact prediction of the error, either choice is adequate.

\paragraph{Identifiability of the electron density.} In the hybrid parameterization of Section~\ref{sec:quantification}, $n_e$ is constrained by the widths of lines with tabulated Stark parameters and by the Saha equations~\eqref{eq:saha}. When few or no lines have tabulated Stark parameters, as is common since many elements are absent from the STARK-B database~\cite{sahalbrechot2015} and many Kurucz lines carry no Stark data, $n_e$ is determined essentially by the Saha equations alone. Whether this suffices depends on the ionization stages observed, their signal-to-noise ratio, and the spectral window. The constrained CRB~\eqref{eq:constrained-crb} settles this question for any given spectrum: $n_e$ is locally identifiable if $\bm U^\top \bm F(\bm\theta) \bm U$ is invertible, and the corresponding diagonal entry~\eqref{eq:constrained-crb} gives the attainable precision. Otherwise, $n_e$ can be measured independently from the Stark broadening of the H$\alpha$ line at $656.28\,$nm~\cite{gigosos2003}.

\section{Practical Considerations}\label{sec:practical-considerations}

This section addresses two practical aspects: how spectral lines are selected for inclusion in the model, and how the parameter vector is initialized. It then discusses the general limitations of the approach.

\paragraph{Line selection.} Before applying the inversion approach described in Section~\ref{sec:quantification} to a measured spectrum, the practitioner must first build the model $\bm\mu(\bm\theta)$, which requires selecting the emission lines to be modeled. The resulting transition list constitutes the \emph{dictionary}. We emphasize that this step is both crucial and challenging, and that quantification can be highly sensitive to the inclusion of poorly chosen lines.
A central difficulty is that line selection involves a trade-off between model completeness and robustness. Including too many lines, especially weak ones, introduces peaks whose amplitudes are comparable to the noise floor; their fitted contributions are then dominated by noise, baseline mismatch, or interference from nearby stronger lines, which can degrade the stability and accuracy of the estimate. Conversely, selecting too few lines may omit medium-amplitude transitions that are present in the measurement. These unmodeled features can overlap with modeled lines from other species and bias the fit: being absent from the dictionary, they cannot be explicitly separated, and the optimizer may attribute their intensity to the wrong element.

In our approach, line selection is performed automatically. The shot-averaged spectrum is passed through a peak-finding step that identifies candidate emission lines. For a candidate centered at grid wavelength $\lambda_{0,j}$, the local signal-to-noise ratio (SNR) is computed using the measurement statistics~\eqref{eq:data-law}:
\begin{equation}
    \mathrm{SNR}_{0,j} = \frac{\bar y[\lambda_{0,j}] }{\sigma_{0,j}}, \quad \sigma_{0,j} = \sqrt{\frac{g\bar y[\lambda_{0,j}]^{\beta}}{N_\mathrm{shots}}},
\end{equation}
where $\bar{y}[\lambda_{0,j}]$ denotes the shot-averaged measurement at the candidate peak position.

Candidates with SNR above a fixed threshold are kept and matched against tabulated transitions from the NIST database~\cite{kramida_nist_2025}. To account for Stark-shift, we consider database transitions whose center lie in an interval around the observed line center. To perform a match, a target species is selected and a synthetic spectrum is computed with~\eqref{eq:discrete-model} at a reference plasma ($T=1$~\si{\electronvolt}, $n_e=10^{17}$~\si{\per\cubic\centi\metre}, $\eta_\mathrm{tot} = 1$~\si{\per\square\nano\metre}) with only the target species included in its composition. The \emph{local} agreement between the synthetic spectrum and the observed line is assessed, together with the \emph{global} agreement between the computed spectrum and the emission pattern observed throughout the entire spectral range. A match is declared if, among the candidate elements, the target species exhibits the highest consistency with the observation. A version of this procedure built for the optically thin case is described in~\cite{michelena-gretsi}.

\paragraph{Initialization.} Because the objective~\eqref{eq:mle-loss} is non-convex,\footnote{The optimization problem might have multiple \emph{local} solutions.} the optimizer requires a physically reasonable starting point. The temperature $T$ is initialized from a Boltzmann plot of the measured line integrals, and the concentrations $\bm c$ from the intercepts of the same plot. The electron density $n_e$ is initialized from the Stark broadening of the H$\alpha$ line~\cite{gigosos2003} or from an argon line~\cite{argon_lines}, depending on availability. The free Stark widths $\bm\gamma$ are initialized from the observed line profiles, by fitting a Voigt profile with the Gaussian width fixed by the instrumental function and extracting the Lorentzian width. Finally, $\eta_\mathrm{tot}$ is initialized by fitting a single optically thin line.

\paragraph{Limitations.} Our method is limited by model mismatch, i.e., the gap between the physical model described by equations and reality. We identify two sources of model mismatch: violations of the assumed plasma state, and line misidentification. The model~\eqref{eq:discrete-model} assumes that the plasma is in LTE and spatially homogeneous. Under carefully selected experimental conditions, both assumptions are reasonable, yet they cannot be guaranteed \emph{a priori}. Approximate homogeneity requires measurements to be taken in an inert-gas atmosphere~\cite{hermann-simulation}, since laser ablation in air is well known to produce plasmas with temperature gradients; this limits the applicability of our method. Misidentification occurs when an observed line is assigned to the wrong element or ion. The risk of misidentification grows with matrix complexity, and quantification is highly sensitive to it: through the closure constraint~\eqref{eq:closure}, an error on one concentration propagates to all others. While the line selection method introduced in this section enabled the quantifications detailed in Section~\ref{sec:exp-validation}, it still requires the list of elements present in the sample as an input. Fully blind, fast and robust qualitative LIBS analysis therefore remains an open problem. Other sources of error also enter the model, such as baseline estimation error and errors in the apparatus response, but we found these to matter less than model mismatch.

\section{Experimental Validation}\label{sec:exp-validation}

In this section, we validate the method from Section~\ref{sec:quantification} on experimental data. We provide a detailed comparison between different variants of MLE CF-LIBS and classical Boltzmann plot approaches. The CRB from Section~\ref{sec:identifiability} is employed to study which elements are quantifiable in each sample. Finally, the MLE CF-LIBS variants are compared in terms of computational cost.

\paragraph{Compared methods.} Two variants of MLE CF-LIBS are contrasted: \emph{Restricted} and \emph{Extended}. The Restricted variant uses only lines for which a Stark parameter is available in the Kurucz database~\cite{kurucz1995}, so that all widths are parameterized by the electron density. The Extended variant implements the hybrid parameterization of Section~\ref{sec:quantification}: lines with available Stark data have their widths parameterized by the electron density, while observed lines without Stark data are still included in the dictionary, with their widths fitted freely. This extracts as much information as possible from the spectrum and maximizes the deployability of the method. For the rare-earth magnet, whose lanthanide lines lack Stark data, the Restricted variant is replaced by a third one, \emph{Extended robust-$\gamma$}, introduced in Section~\ref{sec:rare-earth-quant}.

As baselines, we apply the classical Boltzmann plot method~\cite{ciucci_new_1999} and its self-absorption-corrected variant~\cite{bulajic_procedure_2002}. Every method is deployed on all the transitions it can model: the classical Boltzmann plot is restricted to transitions with upper-level energy $E_k > 4$~\si{\electronvolt} to limit self-absorption, the Restricted MLE CF-LIBS variant to transitions with Stark data, while the corrected Boltzmann plot and the Extended MLE CF-LIBS variants use all observed transitions of the target species.

\paragraph{Performance metric.} The overall performance of the methods considered here is assessed via the \emph{mean absolute log error} (MALE)~\cite{obach1997prediction}, defined by
\begin{equation}
    \label{eq:composition-deviation}
    \mathrm{MALE} = \frac{1}{S}\sum_{s=1}^{S} \big|\log_{10}\big(\hat{c}_s/c_s\big)\big|,
\end{equation}
where $\hat c_s$ is the estimated mass concentration of species $s$ and $c_s$ its certified value. By construction, this performance metric gives the same importance to all elements, irrespective of whether they are dominant or trace elements. We report $10^{\mathrm{MALE}}$, which reads as a multiplicative factor: $10^{\mathrm{MALE}} = 1$ indicates perfect recovery of all concentrations, and $10^{\mathrm{MALE}} = 2$ indicates that the typical element was estimated within a factor of 2, that is, with a relative error between $-50\%$ and $+100\%$. For every method, we report the recovered concentrations and the relative error on each species, and we summarize overall performance with $10^{\mathrm{MALE}}$~\eqref{eq:composition-deviation}.

\begin{rmk}
    A myriad of choices exist for composition similarity metrics. We have chosen~\eqref{eq:composition-deviation} for its interpretability, yet other scale-invariant options are well established in the statistical analysis literature, see for example~\cite{aitchison1982statistical}.
\end{rmk}

\paragraph{Identifiability criterion.} By measuring the sensitivity of the model to each species concentration and each plasma parameter, the CRB~\eqref{eq:constrained-crb} establishes which quantities can be estimated from a given spectrum. A relative CRB exceeding $50\%$ marks a quantity as unquantifiable. We chose this threshold because including a species with such a high CRB was observed to markedly degrade the overall result. The bound is computed at the certified composition, with the plasma parameters optimized to define the operating point. Because the CRB is a property of the model, it is computed for each sample and for each MLE CF-LIBS variant.

\subsection{Aluminum Alloy}\label{sec:aluminium}

In this study, we first investigate the quantification of the certified aluminum alloy reference material MBH Analytical 51X G00H3. The elemental concentrations were determined by the manufacturer using a combination of analytical techniques, including inductively coupled plasma optical emission spectroscopy (ICP-OES), gravimetry, and photometry. The material consists primarily of aluminum, with the remaining elements present at concentrations below \SI{1}{\percent}.

\paragraph{Experimental setup.} Spectra of this sample were recorded using iUMTEK's TX 1000 LIBS system, equipped with an Nd:YAG laser and an Andor ICCD spectrometer with a resolving power measured at 3950. To ensure the validity of the model introduced in Section~\ref{sec:physical-model}, measurements were taken in an argon atmosphere~\cite{hermann-simulation}. For this sample, recordings were taken with a gate delay of \SI{900}{\nano\second}, a gate width of \SI{2}{\micro\second}, a laser pulse energy of \SI{3.0}{\milli\joule} at \SI{1064}{\nano\metre}, and a pulse duration of \SI{7.98}{\nano\second}. The average spot diameter is about \SI{70}{\micro\metre}. At each point of a $5\times5$ grid on the sample surface, 30 cleaning shots were followed by 5 accumulated shots. The measurement $\bar{\bm y}$ is the average of the accumulated shots across the grid.

\paragraph{Composition and identifiability.} Table~\ref{tab:crb-comp-alu} lists the sample composition, the number of lines per element that have database Stark widths (with the number of observed lines in parentheses when it differs) and the relative CRB on each concentration. For both the Extended and Restricted variants, all elements except vanadium and titanium are quantifiable, with relative bounds of a few percent at most. The Extended bounds are marginally tighter for every element. To illustrate the relevance of the CRB, we also included vanadium and titanium in the fit; quantification then failed for both species with every method tested (results not shown).

\begin{table}[!tbp]
    \centering
    \caption{CRB for the aluminum sample under each MLE CF-LIBS variant. Top: certified composition and its relative CRB. $N$ lines: number of modeled lines with a tabulated Stark parameter (total number of modeled lines in parentheses when different). Bottom: plasma parameters and their relative CRB, evaluated at the operating point found by fixing the concentrations to their certified values and optimizing $(T, n_e, \eta_\mathrm{tot})$. Units: $T$ in \si{\electronvolt}, $n_e$ in $10^{17}$\,\si{\per\cubic\centi\metre}, $\eta_\mathrm{tot}$ in \si{\per\square\nano\metre}.}
    \label{tab:crb-comp-alu}
    \label{tab:crb-plasma-alu}
    \footnotesize
    \setlength{\tabcolsep}{4pt}
    \begin{tabular*}{0.7\textwidth}{@{\extracolsep{\fill}}l c r r r c@{}}
        \toprule
            & & & \multicolumn{2}{c}{Rel.\ CRB [\%]} & \\
        \cmidrule(lr){4-5}
            Ele. & \stack{$N$\\lines} & \stack{Conc.\\{[mass\,\%]}} & Extended & Restricted & Quant. \\
        \midrule
            Al & 12 (20) & 97.685 & 0.03   & 0.03   & Yes \\
            Si & 8       & 0.895  & 1.71   & 1.73   & Yes \\
            Cu & 3 (4)   & 0.399  & 2.34   & 2.37   & Yes \\
            Fe & 15 (16) & 0.313  & 1.45   & 1.50   & Yes \\
            Mn & 15 (16) & 0.21   & 1.29   & 1.33   & Yes \\
            Cr & 9       & 0.095  & 3.16   & 3.23   & Yes \\
            V  & 3       & 0.0142 & 167.92 & 174.13 & No  \\
            Mg & 4       & 0.0077 & 1.80   & 1.85   & Yes \\
            Ti & 2 (4)   & 0.0043 & 297.64 & 308.21 & No  \\
        \midrule
            & \multicolumn{2}{c}{Operating point} & \multicolumn{2}{c}{Rel.\ CRB [\%]} & \\
        \cmidrule(lr){2-3}\cmidrule(lr){4-5}
            Param. & Extended & Restricted & Extended & Restricted & \\
        \midrule
            $T$                 & 1.070 & 1.072 & 0.06 & 0.07 & \\
            $n_e$               & 1.44  & 1.48  & 0.37 & 0.37 & \\
            $\eta_\mathrm{tot}$ & 41.9  & 40.3  & 0.39 & 0.40 & \\
        \bottomrule
    \end{tabular*}
\end{table}

In addition to composition identifiability, Table~\ref{tab:crb-plasma-alu} (bottom) gives the plasma parameters at the operating point and their relative CRBs. The operating points and relative CRBs of the two variants match closely, with all three plasma parameters determined to within \SI{0.4}{\percent}.

\begin{table}[!tbp]
    \centering
    \caption{Results for the aluminum sample.
    \emph{Composition:} relative errors $(\hat c_s - c_s)/c_s$ in \%. The Bulaji\'c recursion is reported at the pass closest to the certificate (oracle stopping rule). \emph{Plasma:} estimated parameters. $\tilde\gamma$ is the median fitted Lorentzian width, and $n_e^\mathrm{McW}$ is the McWhirter criterion threshold. The Boltzmann and Bulaji\'c methods do not fit $n_e$, $\eta_\mathrm{tot}$ or widths.}
    \label{tab:results-alu}
    \label{tab:composition-results-alu}
    \label{tab:plasma-results-alu}
    \footnotesize
    \setlength{\tabcolsep}{4pt}
    \begin{tabular*}{0.85\textwidth}{@{\extracolsep{\fill}}c l r r r r r@{}}
        \toprule
            & & \stack{Certified\\{[mass\,\%]}} & Extended & Restricted & Boltz.\ P. & Bulaji\'c \\
        \midrule
            \multirow{8}{*}{\rotatebox[origin=c]{90}{\textit{Composition}}}
            & Al & 97.685  & $\mathbf{-0.9}$ & $\mathbf{-0.9}$ & $-$14  & $-$8.4 \\
            & Si & 0.894  & \textbf{+56}    & +59             & +438   & $-$57  \\
            & Cu & 0.399  & +101            & \textbf{+100}   & +1990  & +1781  \\
            & Fe & 0.313  & $\mathbf{-11}$  & $-$16           & +205   & $-$25  \\
            & Mn & 0.210  & $\mathbf{-19}$  & $-$20           & +108   & $-$44  \\
            & Cr & 0.095  & +33             & \textbf{+29}    & +572   & +63    \\
            & Mg & 0.0077 & +26             & \textbf{+22}    & +7684  & +22753 \\
            & $10^{\mathrm{MALE}}$ & & \textbf{1.328} & 1.335  & 6.389  & 4.590  \\
        \midrule
            \multirow{6}{*}{\rotatebox[origin=c]{90}{\textit{Plasma}}}
            & $T$ [\si{\electronvolt}]                                    & & 1.081  & 1.085  & 1.073 & 0.930 \\
            & $n_e$ [$10^{17}$\,\si{\per\cubic\centi\metre}]              & & 1.56   & 1.56   & --    & --    \\
            & $\eta_\mathrm{tot}$ [\si{\per\square\nano\metre}]           & & 39.6   & 39.5   & --    & --    \\
            & $\tilde\gamma$ [\si{\nano\metre}]                           & & 0.0033 & 0.0025 & --    & --    \\
            & $n_e^\mathrm{McW}$ [$10^{17}$\,\si{\per\cubic\centi\metre}] & & 0.26   & 0.26   & 0.26  & 0.24  \\
            & $n_e/n_e^\mathrm{McW}$                                      & & 6.0    & 6.1    & --    & --    \\
        \bottomrule
    \end{tabular*}
\end{table}

\begin{figure}[!tbp]
    \centering
    \begin{minipage}[c]{0.58\textwidth}
        \centering
        \includegraphics[width=\linewidth]{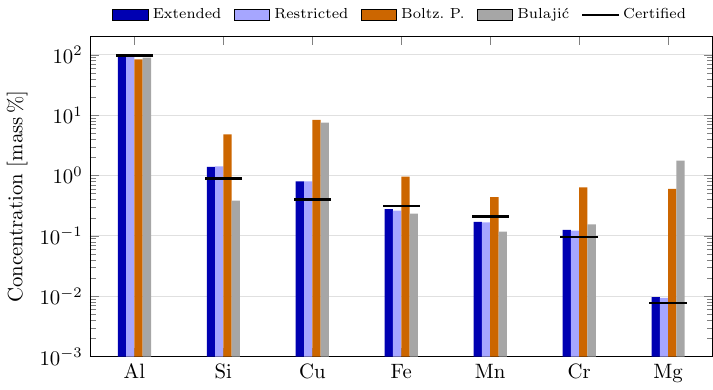}
        \captionof{figure}{Recovered vs. certified concentrations for the aluminum sample.}
        \label{fig:conc-alu}
    \end{minipage}\hfill
    \begin{minipage}[c]{0.38\textwidth}
        \centering
        \captionof{table}{Computational summary of the MLE CF-LIBS variants on the aluminum sample. Loss values are averaged across detector wavelengths.}
        \label{tab:optim-alu}
        \footnotesize
        \setlength{\tabcolsep}{4pt}
        \begin{tabular}{@{}l r r@{}}
            \toprule
                & Extended & Restricted \\
            \midrule
                Initial loss        & 2.21           & 2.21  \\
                Final loss          & \textbf{0.645} & 0.708 \\
                Iterations          & \textbf{30}    & 70    \\
                Time [\si{\second}] & \textbf{18}    & 20    \\
            \bottomrule
        \end{tabular}
    \end{minipage}
\end{figure}

\begin{figure*}[!tbp]
    \centering
    \begin{tikzpicture}
        \node[inner sep=0] (fit) {\includegraphics[width=\linewidth]{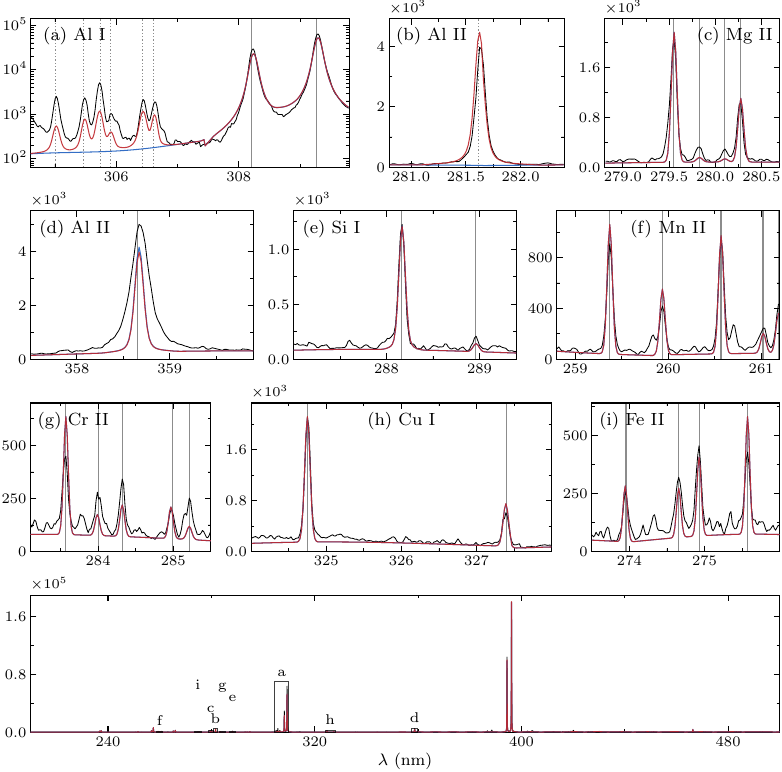}};
        \node[inner sep=0, below=2mm of fit] (legend) {\includegraphics[width=0.8\linewidth]{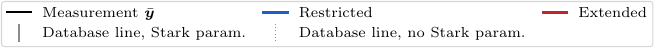}};
    \end{tikzpicture}

    \caption{Fit comparison of the Restricted and Extended MLE CF-LIBS variants for the aluminum sample. Panels (a)--(i) detail spectral windows for each element; the bottom panel shows the full spectrum, with the windows marked by boxes. The transition data for the five-line multiplet in the 305--307~\si{\nano\metre} range (panel a) are taken from~\cite{hermann-simulation}.}
    \label{fig:fits-alu}
\end{figure*}

\paragraph{Results.} Table~\ref{tab:results-alu} reports the composition errors and the estimated plasma parameters, with figure~\ref{fig:conc-alu} representing the estimated concentrations per method visually. Table~\ref{tab:optim-alu} reports the fit quality and computational cost. The recovered concentrations are compared with the certified values in Fig.~\ref{fig:conc-alu}, and the corresponding fits are shown in Fig.~\ref{fig:fits-alu}. Both MLE CF-LIBS variants yield electron densities about 6 times above the McWhirter threshold~\cite{mcwhirter1965}. They clearly outperform the Boltzmann-plot baselines, with $10^{\mathrm{MALE}} = 1.33$ (Extended) and $1.34$ (Restricted), both with an Al error of $-0.9$\,\si{\percent}, against $4.6$ for the self-absorption-corrected Boltzmann plot and $6.4$ for the classical one. The six minor and trace elements are recovered with relative errors of 11--101\,\si{\percent} (Extended) and 16--100\,\si{\percent} (Restricted). The Extended variant gains little over the Restricted one on this sample, as 66 of the 77 observed lines carry tabulated Stark parameters: their per-element errors differ by at most 5 percentage points, and the two converge to the same plasma ($T \approx \SI{1.08}{\electronvolt}$, $n_e \approx \SI{1.6e17}{\per\cubic\centi\metre}$). Starting from the same initial loss (fit error), the Extended variant reaches a lower final loss (0.645 against 0.708) in fewer than half the iterations (30 against 70), for a comparable run time (\SI{18}{\second} against \SI{20}{\second}). Thus, when most lines carry Stark data, also including those that do not leaves the accuracy essentially unchanged while easing convergence.

\FloatBarrier

\subsection{Rare-Earth Magnet}\label{sec:rare-earth-quant}

We now validate our method on a rare-earth magnet sample provided by CEA as part of the MAGNOLIA project~\cite{SIRVEN2025107123}. The sample consists primarily of iron and neodymium, and its composition was determined by ICP-OES. For the rare earths present in this sample (Nd, Pr and Dy), neither the Kurucz~\cite{kurucz1995} nor the STARK-B~\cite{sahalbrechot2015} database provides Stark parameters. Semi-empirical Stark widths have been computed for Nd\,II lines~\cite{popovic2001nd}, but they are not included in these databases. The Restricted variant of the previous section would therefore discard every lanthanide line and is no longer applicable: estimating Stark widths from data turns from a possible performance refinement into a necessity. The presence of Fe, Nd, Dy and Pr produces an extremely dense line spectrum, and many lines are strongly blended with their neighbors. The line selection step of Section~\ref{sec:practical-considerations} then becomes a significant challenge, and not all observed lines can be reliably identified. Furthermore, when a modeled line lies close to unmodeled transitions, the optimizer, which minimizes the global model--data misfit, tends to ``inflate'' its free width to absorb the neighboring emission. In view of this, we replace the Restricted variant with an \emph{Extended robust-$\gamma$} variant, which uses the same line list as the Extended one, but in which the free widths are measured from the data in a preprocessing step and held fixed during the optimization.

\paragraph{Experimental setup.} Spectra were recorded using iUMTEK's TX 1000 LIBS system, equipped with an Nd:YAG laser and a Mechelle spectrometer with a resolving power measured at 4100. As before, measurements were taken in an argon atmosphere. For this sample, recordings were taken with a gate delay of \SI{300}{\nano\second}, a gate width of \SI{1.3}{\micro\second}, a laser pulse energy of \SI{3.0}{\milli\joule} at \SI{1064}{\nano\metre}, and a pulse duration of \SI{7.98}{\nano\second}. The average spot diameter is about \SI{70}{\micro\metre}. At each point of a $5\times5$ grid on the sample surface, 5 cleaning shots were followed by 1 acquisition shot. The measurement $\bar{\bm y}$ is the average of the acquired shots across the grid.

\paragraph{Composition and identifiability.} Table~\ref{tab:crb-comp-magnet} lists the composition, the number of lines per element, the relative CRB on each concentration, and the plasma parameters at the operating point with their relative CRBs. All elements except copper and titanium are quantifiable. Aluminum and cobalt pass the quantifiability threshold defined above, yet have the largest bounds under both the Extended and Extended robust-$\gamma$ variants, with the aluminum CRB reaching \SI{33.64}{\percent} for the latter, close to the \SI{50}{\percent} threshold. The two variants share nearly the same operating point, and both determine $T$ and $n_e$ to within \SI{0.5}{\percent} and $\eta_\mathrm{tot}$ to within \SI{1.3}{\percent}.

\begin{table}[!tbp]
    \centering
    \caption{CRB for the rare-earth magnet sample under each MLE CF-LIBS variant. Top: certified composition and its relative CRB. $N$ lines: number of modeled lines with a tabulated Stark parameter (total number of modeled lines in parentheses when different). An element whose relative CRB exceeds 50\,\% is declared unquantifiable and excluded from the quantification. Bottom: plasma parameters and their relative CRB, evaluated at the operating point found by fixing the concentrations to their certified values and optimizing $(T, n_e, \eta_\mathrm{tot})$. Units: $T$ in \si{\electronvolt}, $n_e$ in $10^{17}$\,\si{\per\cubic\centi\metre}, $\eta_\mathrm{tot}$ in \si{\per\square\nano\metre}.}
    \label{tab:crb-comp-magnet}
    \label{tab:crb-plasma-magnet}
    \footnotesize
    \setlength{\tabcolsep}{4pt}
    \begin{tabular*}{0.75\textwidth}{@{\extracolsep{\fill}}l c r r r c@{}}
        \toprule
            & & & \multicolumn{2}{c}{Rel.\ CRB [\%]} & \\
        \cmidrule(lr){4-5}
            Ele. & \stack{$N$\\lines} & \stack{Conc.\\{[mass\,\%]}} & \stack{Extended\\robust $\gamma$} & Extended & Quant. \\
        \midrule
            Fe & 216 (222) & 66.84 & 1.11    & 0.98    & Yes \\
            Nd &  0 (42) & 21.73 & 1.29    & 1.40    & Yes \\
            Pr &  0 (10) &  5.47 & 2.24    & 3.51    & Yes \\
            Dy &  0 (2) &  3.53 & 3.42    & 4.72    & Yes \\
            B  &  1  &  0.98 & 5.90    & 5.76    & Yes \\
            Co &  5  &  0.90 & 10.26   & 10.16   & Yes \\
            Al &  1  &  0.23 & 33.64   & 32.59   & Yes \\
            Cu &  0 (1) &  0.07 & 1521.09 & 1260.21 & No  \\
            Ti &  10 (12) &  0.05 & 215.54  & 214.09  & No  \\
        \midrule
            & \multicolumn{2}{c}{Operating point} & \multicolumn{2}{c}{Rel.\ CRB [\%]} & \\
        \cmidrule(lr){2-3}\cmidrule(lr){4-5}
            Param. & \stack{Extended\\robust $\gamma$} & Extended & \stack{Extended\\robust $\gamma$} & Extended & \\
        \midrule
            $T$                 & 1.115 & 1.111 & 0.06 & 0.06 & \\
            $n_e$               & 6.29  & 6.25  & 0.45 & 0.45 & \\
            $\eta_\mathrm{tot}$ & 0.710 & 0.729 & 1.21 & 1.04 & \\
        \bottomrule
    \end{tabular*}
\end{table}

\begin{table}[!tbp]
    \centering
    \caption{Results for the rare-earth magnet sample.
    \emph{Composition:} relative errors $(\hat c_s - c_s)/c_s$ in \%. The Bulaji\'c recursion is reported at the pass closest to the certificate; this oracle stopping rule gives an upper bound on what the correction delivers.
    \emph{Plasma:} estimated parameters. $\tilde\gamma$ is the median fitted Lorentzian width, and $n_e^\mathrm{McW}$ is the McWhirter criterion threshold. The Boltzmann and Bulaji\'c methods do not fit $n_e$, $\eta_\mathrm{tot}$ or widths.}
    \label{tab:results-magnet}
    \label{tab:composition-results-magnet}
    \label{tab:plasma-results-magnet}
    \footnotesize
    \setlength{\tabcolsep}{4pt}
    \begin{tabular*}{0.85\textwidth}{@{\extracolsep{\fill}}c l r r r r r@{}}
        \toprule
            & & \stack{Certified\\{[mass\,\%]}} & \stack{Extended\\robust $\gamma$} & Extended & Boltz.\ P. & Bulaji\'c \\
        \midrule
            \multirow{8}{*}{\rotatebox[origin=c]{90}{\textit{Composition}}}
            & Fe & 66.84 & $\mathbf{-14}$  & $-$44         & $-$27  & $-$41           \\
            & Nd & 21.73 & \textbf{+15}    & +82           & --     & $-$38           \\
            & Pr &  5.47 & +13             & +25           & --     & $\mathbf{-0.1}$ \\
            & Dy &  3.53 & $\mathbf{-6.0}$ & +209          & --     & $-$19           \\
            & B  &  0.98 & +149            & \textbf{+64}  & +3142  & +2325           \\
            & Co &  0.90 & +244            & \textbf{+122} & +1313  & +1015           \\
            & Al &  0.23 & +888            & \textbf{+555} & +2844  & +2104           \\
            & $10^{\mathrm{MALE}}$ & & \textbf{2.014} & 2.257  & 11.663 & 4.123           \\
        \midrule
            \multirow{6}{*}{\rotatebox[origin=c]{90}{\textit{Plasma}}}
            & $T$ [\si{\electronvolt}]                                    & & 1.119  & 1.121  & 1.564 & 1.551 \\
            & $n_e$ [$10^{17}$\,\si{\per\cubic\centi\metre}]              & & 6.41   & 6.35   & --    & --    \\
            & $\eta_\mathrm{tot}$ [\si{\per\square\nano\metre}]           & & 0.854  & 1.03   & --    & --    \\
            & $\tilde\gamma$ [\si{\nano\metre}]                           & & 0.0323 & 0.0346 & --    & --    \\
            & $n_e^\mathrm{McW}$ [$10^{17}$\,\si{\per\cubic\centi\metre}] & & 0.34   & 0.34   & 0.41  & 0.40  \\
            & $n_e/n_e^\mathrm{McW}$                                      & & 18.6   & 18.4   & --    & --    \\
        \bottomrule
    \end{tabular*}
\end{table}

\begin{figure}[!tbp]
    \centering
    \begin{minipage}[c]{0.58\textwidth}
        \centering
        \includegraphics[width=\linewidth]{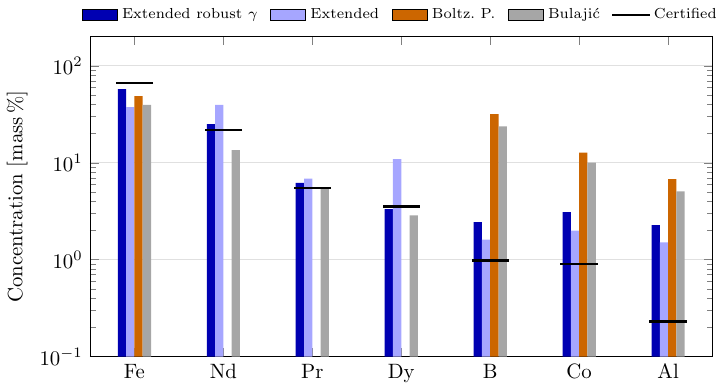}
        \captionof{figure}{Recovered vs.\ certified concentrations for the rare-earth magnet sample (logarithmic scale).}
        \label{fig:conc-magnet}
    \end{minipage}\hfill
    \begin{minipage}[c]{0.38\textwidth}
        \centering
        \captionof{table}{Computational summary of the MLE CF-LIBS variants on the rare-earth magnet sample. Loss values are averaged across detector wavelengths.}
        \label{tab:optim-magnet}
        \footnotesize
        \setlength{\tabcolsep}{4pt}
        \begin{tabular}{@{}l r r@{}}
            \toprule
                & \stack{Extended\\robust $\gamma$} & Extended \\
            \midrule
                Initial loss        & 0.730          & 0.729          \\
                Final loss          & 0.629          & \textbf{0.582} \\
                Iterations          & \textbf{45}    & 335            \\
                Time [\si{\second}] & \textbf{43}    & 398            \\
            \bottomrule
        \end{tabular}
    \end{minipage}
\end{figure}

\begin{figure*}[!tbp]
    \centering
    \begin{tikzpicture}
        \node[inner sep=0] (fit) {\includegraphics[width=0.9\linewidth]{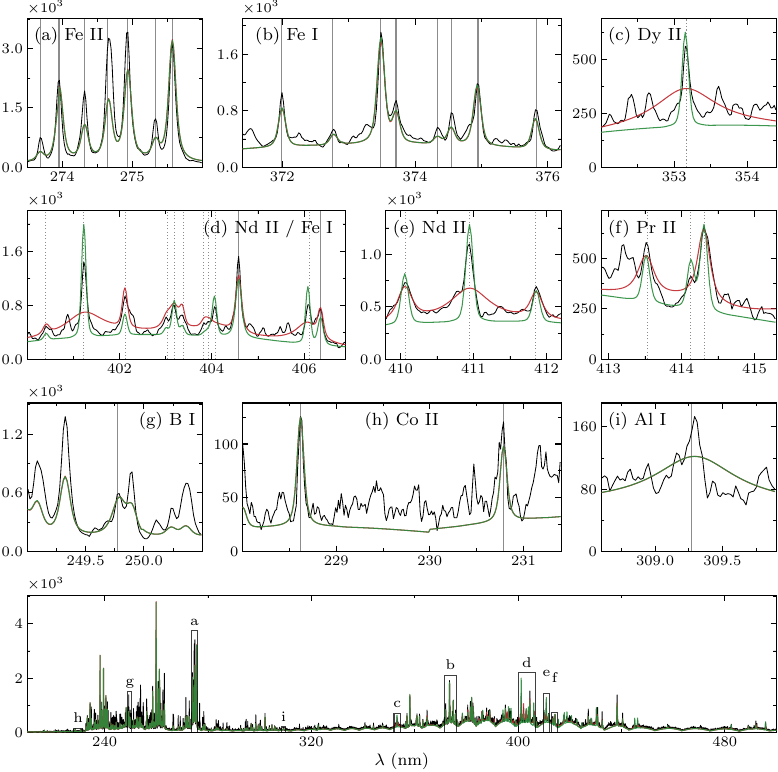}};
        \node[inner sep=0, below=2mm of fit] (legend) {\includegraphics[width=0.8\linewidth]{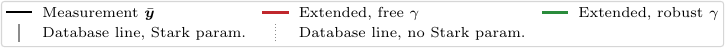}};
    \end{tikzpicture}

    \caption{Fit comparison of the Extended (``free $\gamma$'') and Extended robust-$\gamma$ MLE CF-LIBS variants for the rare-earth permanent magnet sample. Panels (a)--(i) detail spectral windows for each element; the bottom panel shows the full spectrum, with the windows marked by boxes.}
    \label{fig:fits-magnet}
\end{figure*}

\paragraph{Results.} Table~\ref{tab:results-magnet} reports the composition errors and the estimated plasma parameters, and Table~\ref{tab:optim-magnet} the fit quality and computational cost (Experiments were run on a laptop Intel i9-13900H cpu with 32\si{\giga\byte} of RAM); the recovered concentrations are shown in Fig.~\ref{fig:conc-magnet}. As for the aluminum sample, the MLE variants clearly outperform the Boltzmann-plot baselines. The Extended robust-$\gamma$ variant performs best ($10^{\mathrm{MALE}} = 2.01$), recovering Fe within \SI{14}{\percent} and the rare earths Nd, Pr and Dy within \SI{15}{\percent}. The Extended variant ($10^{\mathrm{MALE}} = 2.26$) exhibits degraded performance on Fe and the rare earths, underestimating Fe by over \SI{40}{\percent} and overestimating Dy by over \SI{200}{\percent}, but is more accurate on the minor elements B, Co and Al. Both converge to the same plasma ($T \approx \SI{1.12}{\electronvolt}$, $n_e \approx \SI{6.4e17}{\per\cubic\centi\metre}$) and exceed the McWhirter threshold~\cite{mcwhirter1965} by a factor of about 18, against about 6 for the aluminum sample. From similar initial losses, the Extended variant reaches the better fit (final loss 0.582 against 0.629), but the Extended robust-$\gamma$ variant converges about nine times faster (45 against 335 iterations, \SI{43}{\second} against \SI{398}{\second}). As Fig.~\ref{fig:fits-magnet} shows, the better fit stems from inflated widths absorbing neighboring lanthanide lines (panels c, e and f), which the robust variant prevents by construction. Overall, this experiment shows that estimating Lorentzian widths from the measurement is essential for this sample, but that this estimation must be carefully constrained.

\section{Conclusions and Perspectives}\label{sec:conclusions}

In this article, we formulated calibration-free LIBS as a statistical parameter estimation problem. Building on a single-zone LTE plasma model and a noise model calibrated from repeated shots, we estimated the plasma parameters and the elemental concentrations by maximum likelihood under the closure constraint, using a gradient-based interior-point method. We introduced a hybrid parameterization of the Lorentzian widths, tied to the electron density through tabulated Stark parameters where available and estimated from the data otherwise, so that transitions without broadening data can enter the fit. The likelihood formulation also gives access to the Fisher information matrix and the constrained Cram\'er--Rao bound, which we used to determine which elements can be quantified from a given spectrum.

On a certified aluminum alloy, the method recovered Al within \SI{0.9}{\percent} and six minor and trace elements with a mean absolute log error (MALE) corresponding to $10^{\mathrm{MALE}} = 1.33$, against 4.6 and 6.4 for self-absorption-corrected and classical Boltzmann-plot CF-LIBS. On a rare-earth permanent magnet, whose lanthanide lines have no Stark parameters in standard databases, Fe, Nd, Pr and Dy were recovered within \SI{15}{\percent}. In both samples, the CRB excluded the elements whose lines carry too little information (V and Ti in the alloy, Cu and Ti in the magnet).

Future research directions include improving line selection methods, either through data-driven or sparsity-promoting model-driven approaches such as the one we proposed in~\cite{michelena-gretsi}. Additionally, accounting for the uncertainty of the transition parameters in the optimization process is a natural extension of the present method and would address a widely reported open problem in the community.

\bibliographystyle{plain}
\bibliography{CF_LIBS}

\end{document}